\documentclass[10pt, aps, prd, amsmath, floats,floatfix,twocolumn, superscriptaddress]{revtex4-2}

\def\sideremark#1{\ifvmode\leavevmode\fi\vadjust{\vbox to0pt{\vss
 \hbox to 0pt{\hskip\hsize\hskip1em

 \vbox{\hsize3cm\tiny\raggedright\pretolerance10000
 \noindent #1\hfill}\hss}\vbox to8pt{\vfil}\vss}}}%

\usepackage{mathrsfs}
\usepackage{natbib}
\usepackage{amsmath}
\usepackage{amssymb}
\usepackage{lmodern}

\usepackage[T1]{fontenc}
\usepackage[latin9]{inputenc}
\usepackage{geometry}
\usepackage{subfigure,lmodern, amsmath,amssymb, graphicx, pifont, adjustbox, bm, xcolor}
\usepackage{amsfonts}
\usepackage{geometry}
\usepackage{comment}
\usepackage{mathtools}
\usepackage{slashed}
\usepackage{ragged2e}
\usepackage{braket}
\usepackage{amsthm}

\newtheorem{theorem}{Theorem} 

\usepackage{bm}

\newcounter{mnotecount}

\newcommand{\mnotex}[1]
{\protect{\stepcounter{mnotecount}}$^{\mbox{\footnotesize $\bullet$\themnotecount}}$ 
\marginpar{
\raggedright\tiny\em
$\!\!\!\!\!\!\,\bullet$\themnotecount: #1} }

\renewcommand{\=}{\stackrel{\Sigma}{=}}

\begin{document}

\title{A Distinguishing Observable for Pilot-Wave Theories \\on Closed Timelike Curves}

\author{Samuel Blitz}
 \email{info@blitz.phd}
  
\date{\today}
\begin{abstract}

For the same prepared state, Everettian quantum mechanics and Bohmian mechanics in quantum equilibrium ordinarily predict the same measurement statistics. However, in the presence of closed timelike curves, this is not obvious. We give sufficient conditions under which requiring almost all pilot-wave trajectories to close raises the infimum of the mean energy above the quantum ground-state energy. We illustrate the result with a particle on a ring and a massless Dirac fermion on a spatial torus. In the latter model, an oscillator coupled to chirality has different mean positions in the two descriptions under a specified preparation rule.

\end{abstract}

\maketitle

\noindent

\section{Introduction}
It is often said in the foundations of quantum mechanics that several interpretations of quantum mechanics are empirically indistinguishable. In particular, for the same preparation, the Everettian and de Broglie--Bohm interpretations are ordinarily expected to give the same measurement statistics in quantum equilibrium~\cite{DurrGoldsteinZanghi1992,Bohm1952a,Bohm1952b,Everett1957}. However, as noted by Deutsch~\cite{Deutsch1991}, in the presence of non-trivial global topology---in particular, closed timelike curves (CTCs)---the consistency conditions for single-valuedness differ between an Everettian wavefunction-only interpretation and the Bohmian interpretation, insofar as the Bohmian interpretation includes additional features such as an actual particle with a classically described position. The two descriptions therefore impose different closure conditions.
More recently, in the context of quantum mechanics in and around closed timelike curves, Nikitin~\cite{Nikitin2026} explicitly supplemented Deutsch consistency with closure of a Bohmian configuration. Gavassino~\cite{Gavassino2025} took advantage of the consistency conditions required by Deutsch and supplemented his own universal quantum consistency condition to ensure that interference quantities through the CTCs are single-valued. We adopt this condition as our starting point.

We consider a product spacetime $\Sigma^3\times(\mathbb R/T\mathbb Z)$ with timelike time circles. On its temporal cover $\Sigma^3\times\mathbb R$, let $H$ be a self-adjoint Hamiltonian on $\mathcal H$ and write $U(t)=e^{-iHt/\hbar}$. For $p\in\mathbb R/(2\pi\mathbb Z)$, define the closed phase sector $\mathcal H_p=\ker(U(T)-e^{ip}I)$. A normalized initial state $\psi$ is \textit{quantum admissible} in this sector if $\psi\in\mathcal H_p$. All states in the sector thus recur with a common phase, as in Gavassino's consistency condition~\cite{Gavassino2025}. Note that, for any given eigenstate, there exists \textit{some} $p$ for which this is true. However, requiring several eigenstates to share the same phase constrains their energy differences to integer multiples of $2 \pi \hbar/T$. In this article, we choose the sector containing the covering-space ground eigenspace, so $p \equiv -E_0 T/\hbar \; (\operatorname{mod} 2 \pi)$.

We distinguish recurrence of the wavefunction from closure of the actual configuration. In first-order pilot-wave models the state consists of a wavefunction $\psi$ and a configuration $Q$, such as a particle position or a field configuration~\cite{DurrTeufel2009,Struyve2010}. We require that the trajectories of these classical systems also close under the translation $t \rightarrow t + T$~\cite{Nikitin2026}. In quantum equilibrium, the initial configuration has distribution $\rho_\psi\,dV$, where $\rho_\psi$ is the Born density and $dV$ is the configuration-space volume element~\cite{DurrGoldsteinZanghi1992}. Equivariance means that guidance carries this distribution to $\rho_{\psi(t)}\,dV$ at time $t$. We say that a quantum-admissible state $\psi$ is \textit{Bohm consistent} if $Q_{\psi}(T;q) = q$ for Born-almost every initial configuration $q$, where $Q_{\psi}(t;q)$ is the trajectory starting at $q$ guided by $\psi$.

Bohmian consistency imposes an additional restriction on quantum-admissible states, and in the examples below this restriction is strict. Indeed, we establish that, by constructing the quantum system appropriately, the infima of the mean energy can differ between the two descriptions. To that end, in Section~\ref{sec:toy-model}, we provide a simple toy model that demonstrates this claim. In Section~\ref{sec:theorem}, we establish sufficient conditions for a strictly positive separation. Then, in Section~\ref{sec:4d-model} we construct a four-dimensional Dirac model, and in Section~\ref{sec:experiment} we derive an observable consequence under a specified preparation rule.

\section{A Toy Model} \label{sec:toy-model}
We begin by considering an isolated laboratory following a closed timelike curve with period $T$, containing an ensemble of identically prepared spinless particles with mass $m$ and charge $q$, each confined to a ring of radius $R$ enclosing a magnetic flux $\Phi$. The electromagnetic field tensor vanishes on the ring. Defining the dimensionless flux parameter as $\alpha = \frac{q \Phi}{2 \pi \hbar}$, we may write the position representation Aharonov-Bohm Hamiltonian~\cite{AharonovBohm1959}:
$$H = \tfrac{\hbar^2}{2mR^2} \left(- i \partial_{\theta} - \alpha \right)^2 \,.$$
We use the gauge $A = (\Phi/2 \pi) d \theta$ on the ring and impose periodic boundary conditions. The normalized eigenfunctions in $L^2(S^1)$, indexed by $n \in \mathbb{Z}$, are
$$\psi_n(\theta) = \tfrac{1}{\sqrt{2 \pi}} e^{in \theta}\,,$$
with energy eigenvalues
$$E_n = \tfrac{\hbar^2}{2mR^2} (n-\alpha)^2\,.$$

For the ring we impose common-phase recurrence~\cite{Gavassino2025} on the entire Hilbert space, so $U(T)=e^{ip}I$. Comparing the phase of each Fourier mode with that of $n=0$ gives the following condition for every $n\in\mathbb Z$:
$$\frac{i\hbar n^2 T}{2mR^2} - \frac{i\hbar \alpha n T}{mR^2} \in 2 \pi i \mathbb{Z}\,.$$
Fixing $m$ and $R$, it follows that, to have quantum admissibility, the period and the magnetic flux must satisfy
$$T = \frac{2 \pi m R^2 k}{\hbar} \text{ and } \alpha = \frac{k + 2 \ell}{2k}\,,$$
for some $k \in \mathbb{Z}_{>0}$ and $\ell \in \mathbb{Z}$.
Then,
$$U(T) = e^{-\frac{i \pi (k + 2 \ell)^2}{4k}} I\,,$$
a scalar multiple of the identity, as required.

Observe that for $\alpha \in \mathbb{Z}$, the ground state energy is non-positive; when $\alpha = \frac{2 \mathbb{Z}+1}{2}$, the ground state is degenerate. We will exclude these cases going forward.

So take $k=3$ and $\ell = -1$, so that $T = \frac{6 \pi m R^2}{\hbar}$ and $\alpha = \frac{1}{6}$. The ground state wavefunction $\psi_0$ has eigenvalue $E_{0} = \frac{\hbar^2}{72 mR^2}$.

In de Broglie--Bohm mechanics the wavefunction $\psi$ obeys the Schrodinger equation and guides the actual position $\theta(t)$~\cite{DurrGoldsteinZanghi1992,Bohm1952a,Bohm1952b}. For spinless particles guided by the wavefunction $\ket{n}$, the equation of motion of $\theta$ is given by~\cite{TeufelTumulka2005,DurrTeufel2009}
\begin{align*}
R \dot{\theta}_n =& \tfrac{\hbar}{m} \operatorname{Im} \left[\frac{\tfrac{1}{R}[\partial_{\theta} - i \alpha] \psi_n}{\psi_n} \right] \\
=& \tfrac{\hbar}{mR} (n-\alpha)\,.
\end{align*}
Now lift each trajectory to $\mathbb R$. Closure on the ring after one period requires $\Delta\theta:=\theta(T)-\theta(0)\in2\pi\mathbb Z$. Integrating the guidance equation gives
$$\Delta \theta_n = \frac{\hbar T (n-\alpha)}{mR^2}\,.$$
For the above choices of $T$ and $\alpha$, $\Delta\theta_n=(6n-1)\pi$. Thus no trajectory guided by a single Fourier mode closes after $T$, although each returns after $2T$. We must therefore consider superpositions. Let $\psi = \tfrac{1}{\sqrt{2 \pi}} \sum a_n e^{-i E_n t/\hbar} e^{in \theta}$ where $\sum_{n} |a_n|^2 = 1$, let $v_{\psi}(t,\theta)$ denote the angular velocity field, and, along a trajectory, let $\dot{\theta}_{\psi}(t;q) = v_{\psi}(t,\theta_{\psi}(t;q))$. The angular current is
\begin{multline*}
j_{\psi} = |\psi|^2 \dot{\theta}_\psi \\= \frac{\hbar}{2 \pi mR^2} \sum_{n,j \in \mathbb{Z}} (n - \alpha) \operatorname{Re} \left[ \bar{a}_j a_n e^{i(n-j) \theta - i(E_n - E_j) t/\hbar} \right]\,.
\end{multline*}
By equivariance, the ensemble has density $|\psi(t,\theta)|^2$ at time $t$~\cite{DurrGoldsteinZanghi1992}. The mean angular velocity is therefore
$$\langle v_{\psi} \rangle = \int_0^{2 \pi} |\psi|^2 v_\psi \, d \theta = \frac{\hbar}{mR^2} \sum_{n} (n - \alpha) |a_n|^2\,.$$
As this is time-independent, we may compute the ensemble-averaged angular displacement:
$$\langle \Delta \theta_{\psi} \rangle =  \int_0^T \langle \dot{\theta}_{\psi} \rangle \, dt = 2 \pi k \sum_{n} (n - \alpha) |a_n|^2\,.$$

Suppose that almost every trajectory closes after $T$. Choose two distinct regular closing trajectories and lifts with initial separation $d\in(0,2\pi)$. Let their winding numbers be $w_1,w_2\in\mathbb Z$. By uniqueness of the guidance flow away from nodes~\cite{Teschl2012}, the second lift stays between the first and its translate by $2\pi$. At time $T$ we therefore have $0<d+2\pi(w_2-w_1)<2\pi$, so $w_1=w_2$. Almost every trajectory thus has the same winding number $w$. Averaging gives
$$\langle \Delta \theta_{\psi} \rangle = 2 \pi w\,,$$
and so
\begin{align} \label{wf-constraint}
k \sum_{n} (n - \alpha) |a_n|^2 \in \mathbb{Z}\,.
\end{align}

For a normalized guiding state, the mean energy is the quantum expectation $\langle H\rangle_\psi=\langle\psi,H\psi\rangle$. Requiring trajectory closure restricts the set of states over which we minimize this expectation. As such, the minimizer may not coincide with the Everettian ground state. That is, we wish to minimize $\langle H \rangle_{\psi}$ subject to the constraint in Equation~(\ref{wf-constraint}). For illustrative purposes, let us consider the case where $k=3$ and $\ell = -1$, as before.

After fixing the overall phase, write $\psi=\sqrt{1-\epsilon^2}\,\psi_0+\epsilon\chi$, where $0\leq\epsilon\leq1$, $\chi=\sum_{n\ne0}b_n\psi_n$ and $\|\chi\|_2=1$. The energy expectation is
\begin{multline*}
\langle H \rangle_{\psi} = (1-\epsilon^2) E_0 + \epsilon^2 \langle H \rangle_{\chi} \\= E_0 + \frac{\hbar^2 \epsilon^2}{2mR^2} \sum_{n \neq 0} \left(n^2 - \frac{n}{3} \right) |b_n|^2\,.
\end{multline*}
The constraint becomes
$$\epsilon^2 \sum_{n \neq 0} n |b_n|^2 = \tfrac{w}{3} + \tfrac{1}{6}\,,$$
for some $w \in \mathbb{Z}$.

Now observe that for every integer $n$, $n^2 - \frac{n}{3} \geq \frac{2}{3} |n|$. So, we have that
\begin{align*}
\langle H \rangle_{\psi} - E_0 \geq& \frac{\hbar^2 \epsilon^2}{3mR^2} \sum_{n \neq 0} |n| |b_n|^2 \\
\geq& \frac{\hbar^2 \epsilon^2}{3mR^2} \left|\sum_{n \neq 0} n |b_n|^2 \right| \\
=& \frac{\hbar^2}{3mR^2} \left| \frac{w}{3} + \frac{1}{6} \right| \\
\geq& \frac{\hbar^2}{18mR^2}\,.
\end{align*}
That is, every normalized Bohm consistent state therefore satisfies
$$\langle H \rangle_{\psi} \geq \frac{5 \hbar^2}{72 mR^2}\,.$$
In fact, a straightforward check shows that this bound is sharp, as a Bohm consistent wavefunction with initial condition $\psi(0) = \sqrt{5/6} \psi_0 + \sqrt{1/6} \psi_1$ realizes the equality. So indeed, $\langle H \rangle_{\psi} > E_{0}$. This is to say, if a laboratory can prepare a system in its minimum-energy admissible state, then during a single period one would be able to distinguish between Bohmian ontological commitments and those that only commit to a wavefunction ontology. Of course, if the recording device also returns to its initially blank state after one cycle, any record formed during that cycle must have been erased by the return time~\cite{Gavassino2025}.

\medskip

This system may seem contrived, especially in light of the strange temporal periodicity and finely tuned parameters. So we next ask which features of the energy separation persist for more general guidance laws and configuration spaces.

\section{A pilot-wave energy gap theorem} \label{sec:theorem}
The toy model above has several features that we try to capture in the following theorem. A state whose mean energy is close to $E_0$ must be close to the ground state, and the ground state trajectories do not close. So states guiding closed trajectories cannot get arbitrarily close in energy to the ground state. The theorem below makes this precise for a general guidance law. The hypotheses are as follows: a spectral gap, continuity, and at least one ground-state trajectory that fails to close.

\begin{theorem}
Let $H_p$ be the restriction of a time-independent self-adjoint Hamiltonian $H$ to the phase sector $\mathcal H_p$, and assume the guidance
dynamics on a smooth, finite-dimensional Riemannian configuration manifold $\mathcal Q$ are in quantum equilibrium, deterministic, equivariant, and almost surely
well defined. Suppose:
\begin{enumerate}
\item[(H1)] \emph{Gap.} $E_0=\min\operatorname{spec}(H_p)$ is an eigenvalue
  with finite-dimensional eigenspace $G$, and
  $\operatorname{spec}(H_p)\setminus\{E_0\}\subseteq[E_0+\Delta,\infty)$
  for some $\Delta>0$.
\item[(H2)] \emph{Continuity.} If quantum-admissible states $\psi_k\to\phi\in G$
  with $\langle H_p\rangle_{\psi_k}\to E_0$, then $\rho_{\psi_k}\to\rho_\phi$
  and $j_{\psi_k}\to j_\phi$ in $L^1_{\mathrm{loc}}(\mathcal Q)$.
\item[(H3)] \emph{Non-closure.} Every normalized $\phi\in G$ guides at least
  one trajectory that does not close: there is an open set $U$ on which
  $v_\phi$ is $C^1$, and a point $q_*\in U\cap\operatorname{supp}(\rho_\phi dV)$
  whose trajectory stays in $U$ for $t\in[0,T]$ with $Q_\phi(T;q_*)\neq q_*$.
\end{enumerate}
Then there is $\delta>0$ such that every normalized Bohm consistent $\psi\in\mathcal H_p$
satisfies $\langle H_p\rangle_\psi\ge E_0+\delta$.
\end{theorem}
Essentially, if no ground state is Bohm consistent, then Bohm consistent states cannot approach the ground-state energy.

We prove the theorem in two steps by contradiction. First, we establish that a limiting expectation value to the ground eigenvalue implies uniform-in-time convergence of the state to the ground state. Then, we show that transporting a bump function along the ground-state flow gives a contradiction with closure.

\begin{proof}
Suppose, to the contrary, that normalized Bohm consistent states $\psi_k$ in the chosen sector satisfy $\langle H_p\rangle_{\psi_k}\to E_0$. Let $P_{\mathcal G}$ denote the orthogonal projection onto $\mathcal G$. By the spectral theorem~\cite{Teschl2014}, $H_p-E_0I\geq\Delta(I-P_{\mathcal G})$ as operators. Taking expectation values gives
$$\Delta\|(I-P_{\mathcal G})\psi_k\|^2\leq\langle H_p\rangle_{\psi_k}-E_0\longrightarrow0\,.$$
Since $\|P_{\mathcal G}\psi_k\|\to1$ and $\mathcal G$ is finite dimensional, a subsequence of $P_{\mathcal G}\psi_k$ converges to a unit vector $\phi\in\mathcal G$. The complementary components tend to zero, so the corresponding subsequence of $\psi_k$ also converges to $\phi$. We relabel this subsequence $\psi_k$.

By hypothesis, $\rho_{\psi_k}\to\rho_\phi$ and $j_{\psi_k}\to j_\phi$ in $L^1_{\mathrm{loc}}(\mathcal Q)$. This convergence is uniform in $t\in[0,T]$ on each compact subset of $\mathcal Q$. Indeed, for any sequence $t_k\in[0,T]$, set $\eta_k=e^{iE_0t_k/\hbar}U(t_k)\psi_k$. By unitarity and the ground-state evolution, $\|\eta_k-\phi\|=\|\psi_k-\phi\|\to0$. Moreover, $\langle H_p\rangle_{\eta_k}=\langle H_p\rangle_{\psi_k}\to E_0$. The continuity hypothesis applied to $\eta_k$, together with phase invariance, gives convergence at the times $t_k$. Since the sequence of times was arbitrary, convergence is uniform.

Next, for that $\phi$ choose an initial configuration $q_\ast \in \text{supp}(\rho_{\phi} dV)$ with a trajectory that is regular but does not close. By continuous dependence on initial conditions~\cite{Teschl2012} and compactness of $[0,T]$, there exists an open neighborhood $W \subseteq U$ of $q_\ast$ such that $\Phi^t_{\phi}(W) \subseteq U$ for all $t \in [0,T]$ and $\Phi^T_{\phi}(W) \cap W = \emptyset$.

Now choose some nonnegative compactly-supported function $f \in C^\infty_c (W)$ with $\int_{\mathcal{Q}} f \rho_{\phi} dV > 0$ and define the transported function
$$F(t,q) = \begin{cases} 
 f(\Phi^{-t}_{\phi}(q)) & q \in \Phi^t_{\phi}(W) \\
0 & \text{otherwise}\,.
\end{cases}$$
Set $K=\{\Phi_\phi^t(q):q\in\operatorname{supp}f,\ 0\leq t\leq T\}$. This is a compact subset of $U$ by continuity. For every $t\in[0,T]$, the spatial support of $F(t,\cdot)$ is contained in $K$.
By construction, $F(t,\Phi^t_{\phi}(q)) = f(q)$. So differentiating both sides immediately yields
$$\partial_t F + v_{\phi} \cdot \partial F = 0\,,$$
where $\partial F$ is understood to be the Riemannian gradient on $\mathcal{Q}$.

For Born-almost every $q$, let $Q_k(t)=\Phi_{\psi_k}^t(q)$; then, observe that Bohmian consistency gives $Q_k(T)=Q_k(0)=q$. Writing $w_k(t,x)=v_{\psi_k(t)}(x)-v_\phi(x)$ where $\partial F(t,x)\ne0$ and setting $w_k=0$ elsewhere, we may calculate, from the chain rule that (for almost every $t$)
$$\frac{d}{dt}F(t,Q_k(t))=w_k(t,Q_k(t))\cdot\partial F(t,Q_k(t))\,.$$
Integrating and applying the triangle and Cauchy--Schwarz inequalities yields
\begin{multline*}
|F(T,q)-f(q)|\\
\leq\int_0^T |w_k(t,Q_k(t))|\,|\partial F(t,Q_k(t))|\,dt\,.
\end{multline*}
By averaging over initial configurations and using equivariance~\cite{DurrGoldsteinZanghi1992}, we obtain

\begin{multline*}
\int_{\mathcal Q}\rho_{\psi_k}|F(T,q)-f(q)|\,dV\\
\leq\int_0^T\!\int_K |j_{\psi_k(t)}-\rho_{\psi_k(t)}v_\phi|\,|\partial F|\,dV\,dt\,.
\end{multline*}
Since $M:=\sup_{[0,T]\times K}|\partial F|$ is finite, it follows that
\begin{multline}\label{main-ineq}
\int_{\mathcal Q}\rho_{\psi_k}|F(T,q)-f(q)|\,dV\\
\leq M\int_0^T\|j_{\psi_k(t)}-\rho_{\psi_k(t)}v_\phi\|_{L^1(K)}\,dt\,.
\end{multline}

Since $v_{\phi}$ is bounded on $K$ and $j_{\phi} = \rho_{\phi} v_{\phi}$, the uniform convergence in time established earlier implies that the right-hand side of Inequality~(\ref{main-ineq}) tends to zero. 
But because $F(T,q)$ is only non-zero when $q \not \in W$ and $f$ is compactly supported on $W$, it follows that the support of $F(T, \cdot)$ and $f$ are disjoint. So,
$$\int_{\mathcal{Q}} \rho_{\phi} |F(T,q) - f(q)| > 0\,,$$
a contradiction. 
\end{proof}

\subsection{Application to the toy model}
For the ring, $\mathcal Q=S^1$. We consider smooth periodic states for which the guidance flow is equivariant and defined on $[0,T]$ for Born-almost every initial position. At $\alpha=1/6$ the ground eigenspace is spanned by $\psi_0$, and the first excitation gap is $E_1-E_0=\hbar^2/(3mR^2)$.

Let $\psi_k$ be normalized finite-energy wavefunctions converging in $L^2(S^1)$ to a normalized ground state $\phi$, with $\langle H\rangle_{\psi_k}\to E_0$. Then
\begin{align*}
|\rho_{\psi_k} - \rho_{\phi}| =& \left| |\psi_k| - |\phi| \right| (|\psi_k| + |\phi|) \\
\leq& |\psi_k - \phi| (|\psi_k| + |\phi|)\,.
\end{align*}
Integrating, we have that
\begin{align*}
|| \rho_{\psi_k} - \rho_{\phi}||_{L^1(S^1)} \leq& \int_{S^1} |\psi_k - \phi| (|\psi_k| + |\phi|) \\
\leq&  ||\psi_k - \phi||_{L^2(S^1)} \;|| (|\psi_k| + |\phi|) ||_{L^2(S^1)} \\
\leq& 2 ||\psi_k - \phi||_{L^2(S^1)} \,
\end{align*}
where the second inequality is Cauchy--Schwarz. The final expression tends to zero. A similar argument implies that $j_{\psi_k}$ converges to $j_{\phi}$ in the $L^1(S^1)$.

The ground-state density is $1/(2\pi)$, so its support is all of $S^1$. For the parameters chosen above, $\Phi_\phi^T(q)=q-\pi\pmod{2\pi}$ for every $q\in S^1$. Thus every initial position satisfies the nonreturn hypothesis.

Thus it follows that the hypothesis of the theorem applies to our toy model non-trivially. Indeed, had we chosen different parameters, the hypotheses would not have been satisfied and thus we could not establish a pilot-wave energy gap.

\section{A four-dimensional Dirac model} \label{sec:4d-model}
We again consider an isolated laboratory trapped in a closed timelike curve with period $T$. We take the spacetime to be locally Minkowskian, with topology $\mathbb{S}^1_T \times \mathbb{T}^3$. The spatial torus has side lengths $(T, T/b, T/b^2)$, where $0<b<1$ is taken to be transcendental and we are working in units where $c=1$.

We consider a single massless Dirac fermion with periodic spatial boundary conditions. In the $(+---)$ convention, let $\alpha^i=\gamma^0\gamma^i$ and $\gamma^5=i\gamma^0\gamma^1\gamma^2\gamma^3$. The chiral projectors are $P_{R,L}=(I\pm\gamma^5)/2$, with the upper sign for right chirality~\cite{Dvornikov2020}. We define the chirality-dependent Hamiltonian
$$H = \boldsymbol{\alpha} \cdot \boldsymbol{\Pi} + \mathcal{E} (-r P_R + (1-a) P_L)\,,$$
where the shifted momentum is
$$\boldsymbol{\Pi} = -i \hbar \nabla + \mathcal{E} \left(r P_R \boldsymbol{e}_y + a P_L \boldsymbol{e}_x \right)\,,$$
where $\mathcal{E} =\frac{2 \pi \hbar}{T}$, $r = b/3$, and $a = \frac{1-r}{2}$. We work on the positive spectral subspace of $K:=\boldsymbol{\alpha}\cdot\boldsymbol{\Pi}$. Since $[\alpha^i,\gamma^5]=0$ and $P_L,P_R$ are constant, both projectors commute with $K$ and its spectral projections. Thus $H$ and the interaction in Section~\ref{sec:experiment} preserve this subspace. All covering-space energies below refer to this restriction. While this Hamiltonian is indeed engineered, similar chirality-dependent background potentials arise in the electroweak interaction of fermions with moving matter~\cite{Dvornikov2020}.

Given such a Hamiltonian, the (covering-space) energy eigenvalues split between right- and left-handed fermions according to
\begin{align*}
E_R(\boldsymbol{n}) =& \mathcal{E} \sqrt{n_x^2 + (b n_y + r)^2 + b^4 n_z^2} - r \mathcal{E}\,, \\
E_L(\boldsymbol{n}) =& \mathcal{E} \sqrt{(n_x + a)^2 + b^2 n_y^2 + b^4 n_z^2} + \mathcal{E}(1-a)\,,
\end{align*}
where $\boldsymbol{n}\in\mathbb{Z}^3$ labels the canonical momentum $\mathcal{E}(n_x,bn_y,b^2n_z)$.

Now recall that in order for an element $\psi$ of the covering Hilbert space to be an element of the $p$-sector Hilbert space $\mathcal{H}_p$, we must have $U(T)\psi=e^{ip}\psi$, where $p$ is independent of the state in that sector~\cite{Gavassino2025}. For simplicity, we assume in both interpretations that the physical sector is the one containing the covering-space ground state, prior to imposing Bohmian consistency. That is, if $E_0$ is the ground state energy, we take
$$\mathcal{H}_{\rm phys}=\ker\left(e^{-i(H-E_0 I)T/\hbar}-I\right)\,.$$
With this particular Hamiltonian, the unique ground state is $\psi_R(0,0,0)$ with $E_0=0$. So $p=0$ and we have
\begin{align*}
\mathcal{H}_0 = \overline{\operatorname{span}}\{\psi_R(0,0,0),\psi_L(n,0,0) : n\geq 0\}\,.
\end{align*}
Indeed, setting either energy equal to $j\mathcal{E}$, $j\in\mathbb{Z}_{\geq 0}$, isolating the square root and squaring, we obtain a polynomial equation in $b$. As $b$ is transcendental, each coefficient must vanish. Comparing the coefficients of $b$ gives $j=0$ for right-handed fermions and $n_x=j-1$ for left-handed fermions. In the latter case, substitution gives $n_y=n_z=0$ and the original equation requires $j\geq 1$.

Now we consider the pilot-wave energy gap. The ordinary Dirac probability density is defined as $\rho = \psi^{\dagger} \psi$ and the current is $\boldsymbol{j} = \psi^{\dagger} \boldsymbol{\alpha} \psi$. The guidance equation is therefore~\cite{TeufelTumulka2005,DurrEtAl1999}
$$\dot{\boldsymbol{X}} = \frac{\psi^\dagger \boldsymbol{\alpha} \psi}{\psi^{\dagger} \psi}\,.$$
We now apply the theorem of Section~\ref{sec:theorem} to the $p=0$ sector. As before, we assume quantum equilibrium and almost surely well-defined, equivariant guidance dynamics. On $\mathcal H_0$ the smallest positive eigenvalue is $\mathcal E$, so the sector spectral gap is $\Delta=\mathcal E$. Furthermore, for normalized spinors $\psi$ and $\phi$, Cauchy--Schwarz and $\|\alpha^i\|=1$ give
$$\max\{\|\rho_\psi-\rho_\phi\|_1,\|j^i_\psi-j^i_\phi\|_1\}
\leq 2\|\psi-\phi\|_2\,,$$
for each $i$, so the required convergence follows.

Now, observe that for a plane wave of definite chirality on the chosen branch, $\dot{\boldsymbol{X}} = \boldsymbol{p}/|\boldsymbol{p}|$, where $\boldsymbol{p}$ is the appropriately shifted momentum vector. Indeed, $\{K,\alpha^i\}=2\Pi_i$. It follows that $\dot{\boldsymbol{X}}_R = \boldsymbol{e}_y$ and hence, on lifting the $y$-coordinate to $\mathbb{R}$, $X_y(T) = X_y(0) + T$. Since the $y$-circle has circumference $T/b>T$, no ground-state trajectory closes after $T$. The ground-state density is positive and uniform, so we may take $U=\mathbb T^3$ in the theorem.

In fact, we can say precisely how large the gap is. All of the left-handed modes in this sector have the same spinor polarization and velocity $\boldsymbol{e}_x$. Any superposition of these modes factors into a common spinor and a scalar amplitude. Away from nodes its velocity is $\boldsymbol e_x$, so almost every trajectory winds once around the $x$-circle in time $T$. Furthermore, as the $\alpha^i$ preserve chirality, there are no cross terms between chiralities in the current, so
$$\dot X_y = \frac{|P_R\psi|^2}{\rho}\,.$$
For any state in this sector define $\Delta X_y=X_y(T)-X_y(0)$ using a continuous lift to $\mathbb R$. Closure requires $\Delta X_y$ to be an integer multiple of $T/b$. As $0\leq \Delta X_y\leq T<T/b$, we necessarily have $\Delta X_y=0$. Ensemble-averaging as in Section~\ref{sec:toy-model} and using conservation of chirality, we find that
\begin{equation}\label{eq:dirac-winding}
0=\langle\Delta X_y\rangle
=\int_0^T\|P_R\psi(t)\|_2^2\,dt
=T\|P_R\psi(0)\|_2^2\,.
\end{equation}
Thus, all and only the purely left-handed states in this sector have Bohmian consistency. The minimum ensemble-averaged energy is therefore $\mathcal{E}=2 \pi \hbar/T$ in the pilot-wave theory and zero in the Everettian theory.

\section{An idealized experiment} \label{sec:experiment}
In exotic scenarios like these, it is generally not sufficient to construct a state with unusual properties. One must check that these properties are measurable. For the model constructed in Section~\ref{sec:4d-model}, we can indeed specify an idealized measuring apparatus that, given a statistical assumption about preparation, could distinguish between the relevant interpretations. To that end, we introduce an interacting nonrelativistic oscillator with coordinate $Y$, mass $m$, and angular frequency $\omega = 2 \pi/T$. The oscillator plays the role of our measuring apparatus and couples to the chirality of the detecte
d fermion. Indeed, we specify the Hamiltonian $H_{\rm tot}=H+H_{\rm osc}$, where
$$H_{\rm osc} = \tfrac{1}{2m} p_Y^2 + \tfrac{1}{2} m \omega^2 (Y - s P_L)^2 - \tfrac{\hbar \omega}{2}\,,$$
and $s>0$ is a shift in the equilibrium position of the oscillator when interacting with a left-handed fermion. Note that regardless of the interaction, the spectrum of the oscillator is unchanged, i.e. $\operatorname{Spec}(H_{\rm osc}) = \{k \mathcal{E} : \, k \in \mathbb{Z}_{\geq 0}\}$~\cite{Teschl2014}. Because the fermion Hamiltonian $H$ commutes with $P_L$, chirality is conserved and we have
$$e^{-iH_{\rm tot}T/\hbar}=e^{-iHT/\hbar}\otimes I\,.$$
The covering-space ground-state energy remains zero. Before we impose trajectory closure, the quantum-admissible sector of the coupled system is therefore $\mathcal H_0\otimes L^2(\mathbb R)$.

Now the interaction does not change the form of the fermion guidance equation. In particular, Equation~\eqref{eq:dirac-winding} still holds for the joint wavefunction, with the norm now taken over $\mathbb{T}^3\times\mathbb{R}$. So Bohmian consistency still requires $P_R\Psi=0$ for the joint wavefunction $\Psi$, even when the fermion and oscillator are entangled. As $H_{\rm osc}\geq 0$, the minimum Bohmian mean energy is at least $\mathcal{E}$.

Denote by $\chi_{0,s}$ the oscillator ground state centered at $s$. As the ground-state wavefunction can be chosen real and has no nodes, the guided oscillator coordinate $Y(t)$ is constant~\cite{TeufelTumulka2005}. Thus, $\psi_L(0,0,0) \otimes \chi_{0,s}$ is Bohm consistent and attains the minimum energy $\mathcal{E}$. The Everettian ground state is $\psi_R(0,0,0) \otimes \chi_{0,0}$ with energy zero. Hence the interaction preserves the energy gap $2 \pi \hbar/T$.

Now, a short calculation of commutators using the Heisenberg equation~\cite{Teschl2014} yields an equation of motion for the position operator $Y$, namely
$$\ddot Y=-\omega^2(Y-sP_L)\,.$$
For any stationary ensemble, $\langle \dot Y \rangle = 0$, so taking expectation values of the above for such a stationary ensemble, we find that
\begin{align} \label{Y-expectation}
\langle Y \rangle = s \operatorname{Pr}(L)\,.
\end{align}

We assume that independent copies are prepared by sampling the stationary product eigenstates admissible in each theory, with weights proportional to $\exp[-E_{\rm tot}/(k_B\Theta)]$ at a common temperature $\Theta>0$~\cite{PathriaBeale2011}. We take the fermion eigenstates of Section~\ref{sec:4d-model} and the oscillator number states about the corresponding equilibrium positions. The oscillator number eigenfunctions can be chosen real, so the oscillator velocity vanishes wherever the density is positive. Thus almost every joint trajectory closes for each of these left-handed product states.

Because $P_R \Psi = 0$ for every Bohm consistent state, necessarily we have that, for this stationary thermal ensemble, $\operatorname{Pr}_B(L) = 1$. On the other hand, writing $z=\exp[-\mathcal{E}/(k_B\Theta)]$ and recalling that the $j=0$ state is a right-handed fermion in the Everettian picture, the probability of measuring a left-handed state in the ensemble is
$$\operatorname{Pr}_{\rm Ev}(L)=\frac{\sum_{j\geq 1}z^j}{\sum_{j\geq 0}z^j}=z\,.$$
So from Equation~(\ref{Y-expectation}), we have that
$$\langle Y \rangle_{\rm{Ev}} = s e^{-\mathcal{E}/k_B \Theta} \quad \text{ and } \quad \langle Y \rangle_{\rm{B}} = s\,.$$
The right-handed fermion mode, summed over all oscillator levels, has Everettian probability $1-z$. Thus $\langle Y\rangle_{\rm B}-\langle Y\rangle_{\rm Ev}=s(1-z)$. Under the stated preparation rule the two ensembles predict different mean pointer positions. For an identical preparation admissible in both theories, the single-time position distributions agree.

\section{Conclusion}
In this article, we established that, in the presence of a closed timelike curve, wavefunction-only interpretations and pilot-wave interpretations of quantum mechanics may be distinguishable by examining which states are permissible. This occurs because of the additional ontological commitments that are present in the two theories that lead to different allowed energy levels. In fact, it is not just a quirk of the system that is not measurable: we showed that, at least in one example, a fairly straightforward experimental protocol can measure this behavior.

It is worth pointing out, however, that underlying our general theorem in Section~\ref{sec:theorem} and the behavior of our constructed examples are several key assumptions, any of which may fail in the true physical theory. First, as mentioned in the Introduction, we assumed that the relevant quantum admissible sector is that which preserves the ground state. While this assumption may be loosened, it is not clear what the correct prescription of quantum admissible sector is appropriate for a given system. Indeed, it may be the case that all such sectors are admissible in a CTC spacetime, but that quantum admissibility becomes a superselection principle, cf.~\cite{Gavassino2025}. Furthermore, we assumed without further discussion that all Bohmian configuration spaces were always in quantum equilibrium~\cite{DurrGoldsteinZanghi1992,Valentini1991}. If this assumption is dropped, some of the results still stand, but the general measure-theoretic results of the main theorem would need modification. Next, we assumed in Section~\ref{sec:experiment} that a specific thermalization preparation is possible; in the presence of a CTC, this may not be the case. And finally, our spacetimes were quite fine-tuned and ad hoc; however, for the purposes of a thought experiment, we believe this is appropriate.

Of course, wavefunction-only and pilot-wave interpretations are not the only interpretations or theories of quantum mechanics. Dynamical collapse theories are, in principle, distinguishable from wavefunction-only theories even without the presence of a CTC~\cite{Bassi2013}, and still other interpretations have other ontological commitments. We leave the investigation of other interpretations in a similar framework to future work. Our argument assumes deterministic trajectories on a finite-dimensional configuration manifold. Extending it to pilot-wave quantum field theories, including models with stochastic particle creation and annihilation~\cite{Tumulka2025,DurrEtAl2005}, remains open here.

It is finally worth considering that other analogous distinctions may arise from different global consistency conditions, such as different spatial topologies. Note that in this article, the examples constructed existed in compact spaces. However, as the general theorem shows, this is not, strictly, required.

It is not clear that closed timelike curves can even, in principle, exist~\cite{Hawking1992}. Nevertheless, that global topology can seemingly distinguish between otherwise empirically equivalent interpretations of quantum mechanics suggests that we should not relegate the study of quantum mechanical ``interpretations'' to the annals of philosophy.

\section*{AI Use Disclosure}
OpenAI's ChatGPT 6.2 Sol and 6.3 Astra were used to assist with mathematical computations, explore proof strategies, and critically scrutinize mathematical arguments. The author independently verified the resulting calculations and mathematical arguments and takes full responsibility for the contents of the manuscript.

\bibliographystyle{unsrt}
\bibliography{bohmian-CTCs}

\end{document}